\documentclass[aps,pra,10pt,twocolumn,superscriptaddress,floatfix]{revtex4-2}
\usepackage{amsmath,amssymb,mathrsfs,bm,graphicx,booktabs,placeins,hyperref}
\hypersetup{colorlinks=true,linkcolor=blue,citecolor=blue,urlcolor=blue}

\providecommand{\D}{}
\renewcommand{\D}{\mathcal D}
\newcommand{\tr}{\operatorname{Tr}}
\newcommand{\Lio}{\mathcal L}
\newcommand{\ket}[1]{|#1\rangle}

\newcommand{\kb}[2]{|#1\rangle\langle#2|}
\newcommand{\ssrho}{\rho_*}

\begin{document}
	\title{Charge-resolved spectral sum rule and relaxation control in dissipative XXZ spin systems}
	\author{Alireza Nourmandipour}
	\email{anourmandip@sirjantech.ac.ir}
	\affiliation{Department of Physics, Sirjan University of Technology, Sirjan, Iran}
	\author{Roohollah Aliabadi}
	\email{r.aliabadi@sirjantech.ac.ir}
	\affiliation{Department of Physics, Sirjan University of Technology, Sirjan, Iran}
	\begin{abstract}
		We derive an exact spectral sum rule for spin-$1/2$ networks with pairwise XXZ interactions and correlated excitation-raising and lowering Lindblad jumps. The mean decay rate, including the stationary zero where present, is identical in every excitation-number-difference sector and depends only on the trace of the full Kossakowski matrices. The identity fixes the finite-time volume contraction in each physical charge subspace. At a common faithful stationary state and fixed Kossakowski trace, improving trace-distance relaxation for one initial deviation at a specified time necessarily worsens it for another in the same subspace. To illustrate the distinction, we study an effective reservoir-engineering model of three spins with continuously tunable dissipative correlations. At equal bare-frequency occupation parameters and positive boundary rates, the stationary state is a common faithful product state, unique under the stated connectivity condition; the diagonal dissipative coefficients remain fixed. At the isotropic, zero-detuning reference point, increasing central correlations from independent to collective dissipation decreases the neutral-sector gap by $39.0\%$ and increases the first-coherence gap by $9.7\%$. A change in detuning permits an exchange of the sector setting the global gap, without closing it. Degenerate weak-dissipation theory relates the contrasting responses to transition interference and resonant Bohr-frequency clusters; the enhancement of the coherence gap is sensitive to anisotropy, detuning, and temperature. Mode-resolved sensitivities quantify the competing contributions of the two collective channels. Sector-selected initial deviations exhibit contrasting trace-distance relaxation times at a specified threshold. These results separate exact spectral constraints from parameter-dependent relaxation control at a common stationary target.
	\end{abstract}
	\maketitle
	
	\section{Introduction}
	The interaction of a quantum system with its environment gives rise to irreversible processes such as energy relaxation and decoherence. Although these processes can compromise quantum information, suitably designed system--environment couplings can turn dissipation into a resource for quantum-state preparation and control. Quantum reservoir engineering was introduced in the context of trapped ions and subsequently extended to dissipative state preparation and quantum information processing \cite{Poyatos,Verstraete}. Dissipatively generated steady-state entanglement has also been demonstrated experimentally \cite{Krauter}. In these applications, both the properties of the target state and the time required to approach it are of physical and practical interest.
	
	For Markovian open quantum systems, the complex eigenvalues of the Liouvillian characterize the decay and oscillation of dynamical modes. In finite systems with a unique globally attractive stationary state, the Liouvillian spectral gap determines the slowest asymptotic exponential scale. Studies of dissipative spin systems have revealed that the gap depends on the interaction parameters, dissipation strength, and spatial arrangement of the reservoirs \cite{Znid}. Nevertheless, an operational relaxation time need not be determined by the inverse gap alone: mode amplitudes, nonorthogonality of eigenmodes, and the chosen measure of distance from stationarity may be important \cite{Mori,Mori2}. This distinction has motivated strategies for accelerating relaxation, including unitary preparation that suppresses the slowest mode in the quantum Mpemba effect \cite{Carollo,Kochsiek,AresReview} and, more recently, preparation protocols that suppress multiple modes \cite{BeatoTeza}. A different route is to modify the generator itself, as in relaxation control through Liouvillian exceptional points and Floquet engineering \cite{Zhou}, or through the choice of jump operators and system geometry \cite{Li2026}.
	
	Symmetries provide a means of organizing the relaxation spectrum beyond its global gap. In particular, a weak symmetry of a Lindblad generator can decompose the operator space into invariant sectors even when the corresponding system observable is not conserved \cite{Buca,CattaneoSym}. For systems with excitation-number covariance, these sectors are labeled by the difference in excitation number between the ket and bra of an operator. Different sectors can therefore govern population and intra-excitation-number dynamics, on the one hand, and coherences between different excitation-number subspaces, on the other. Symmetry-protected coherent relaxation has been investigated in an XXZ spin chain with dephasing \cite{VanCaspel}. Such a decomposition makes it possible to distinguish the slowest accessible relaxation rate in a specified sector from the global slowest rate. Recent work on long-range XXZ chains with local dephasing exploits symmetry-restricted access to slow modes to produce a strong quantum Mpemba effect \cite{Wei2026}; here we instead change the correlated ladder dissipator itself.
	
	Another important ingredient in multispin open systems is the spatial correlation of dissipative processes. When several emitters couple to a common environment, their transition amplitudes may interfere, producing collective decay channels with enhanced or suppressed rates. The physical origin of these effects is familiar from the theory of cooperative spontaneous emission \cite{Dicke,Lehmberg}. In interacting qubit systems, common reservoirs can induce synchronization, subradiance, and entanglement \cite{CattaneoBath}, and correlated environments can also support symmetry-organized exceptional dynamics \cite{Bittner2026}. Common-reservoir effects on multiqubit entanglement have also been studied in Markovian and non-Markovian regimes \cite{Nour2016}, and stationary multipartite entanglement has been investigated in interacting atoms coupled to an optical cavity \cite{Vafafard2022}. Tunable dissipative maps interpolating between local and collective dissipation have been considered in the context of stationary entanglement generation \cite{NourGlocal2016}. More recently, a distinct mechanism based on fluctuations of network connectivity has been shown to generate effective collective dissipators and modify relaxation through correlations in the fluctuating interactions \cite{NourMancini2026}. In a GKLS description, such correlations can be encoded in the off-diagonal entries of the Kossakowski matrices. Varying these entries, while keeping the diagonal self terms fixed, is thus distinct from simply multiplying all dissipative coefficients by a common factor. It need not, however, leave the jump-event rate of a given state unchanged.
	
	The question of how relaxation rates constrain one another has also received considerable attention. Complete positivity imposes universal inequalities connecting individual decay rates to their sum \cite{UniversalConjecture,UniversalRates}, and additional relations have been established for semigroups covariant under a maximally commuting subgroup of the unitary group \cite{CovariantRates}. These inequalities do not by themselves determine the mean rate in a specified excitation-number-difference sector. Volume contraction has also been used to characterize open-system dynamics \cite{Lorenzo} and to constrain coherent control of dissipative evolution \cite{Dive}. Resolving that contraction into symmetry subspaces provides a way to ask whether changing the dissipator can improve relaxation for all preparations within a particular subspace. They motivate a more specific question for interacting spin networks with correlated ladder jumps: can the mean decay rate in each excitation-number-difference sector be determined exactly from the dissipative coefficients? If it is fixed, does redistribution of rates within a sector still permit selective changes of its spectral gap, while leaving the stationary target unchanged? Addressing these questions requires distinguishing exact constraints on the spectrum from the response of particular slow modes.
	
	To investigate this problem, we consider spin-$1/2$ networks with pairwise XXZ interactions and correlated excitation-raising and lowering channels. The class preserves excitation-number covariance and allows the dissipative correlations to be varied through the Kossakowski matrices. As a small illustrative model, we select a three-spin XXZ chain with local boundary reservoirs and a tunably correlated reservoir acting on two neighboring spins. A related reservoir architecture was used in a study of stationary heat transport and thermal rectification \cite{Nour2026}; here the focus is instead on the approach to stationarity. Equal bare-frequency occupation parameters yield a common faithful product stationary state, which is unique under the connectivity conditions specified below. The diagonal dissipative coefficients are held fixed to isolate the role of their correlations. The geometry provides a minimal setting with an interior spin, local boundary relaxation and a neighboring pair coupled to a common channel. In particular, site 3 participates in both the right boundary and central channels, whereas site 2 has no direct boundary channel. This permits a comparison with boundary-only relaxation and isolates the effect of correlating the two central channels without changing their self terms. The small chain permits the complete Liouvillian spectrum, its symmetry decomposition, and the transient dynamics to be examined without truncation. An effective GKLS reservoir-engineering model is used rather than a microscopic equilibrium master equation for the full interacting Hamiltonian.
	
	For the general network class, we establish an exact charge-resolved spectral sum rule: the mean decay rate, including stationary zeros where present, is the same in all excitation-number-difference sectors and is determined by the trace of the full Kossakowski matrices. This constrains rate redistribution separately in each sector but does not fix its gap. The corresponding finite-time contraction identity rules out a strict improvement for one preparation without a compensating worsening for another in the same physical charge subspace, at a common faithful stationary target and fixed trace. In the three-spin example, changing central correlations from independent to collective dissipation reduces the neutral-sector gap and increases the first-coherence gap near the isotropic, zero-detuning reference point. Detuning can change which sector determines the global gap without closing it. Degenerate weak-dissipation theory identifies the role of transition interference and resonant Bohr-frequency clusters; the coherence-gap enhancement is sensitive to anisotropy and detuning. Time-domain calculations then demonstrate contrasting relaxation times for sector-selected initial deviations at a specified trace-distance threshold. We also quantify the contributions of symmetric and antisymmetric channels to the slow-mode sensitivities and examine representative changes in temperature and rate ratios. The sum rule and its volume-contraction consequence are exact under their stated hypotheses, whereas the individual gap responses are parameter-dependent results of the illustrative model.
	
	The paper is organized as follows. Section~\ref{sec:model} defines the model and establishes its stationary-state and symmetry properties. Section~\ref{sec:sum} derives the spectral sum rule and its finite-time consequence. Sections~\ref{sec:results} and \ref{sec:mechanism} examine selective gap control and its physical mechanism, respectively. Section~\ref{sec:time} analyzes transient relaxation, followed by the discussion and conclusions. The appendices and Supplemental Material~\cite{Supplement} provide supporting analytical and numerical details.
	
	\section{Model and stationary-state properties}\label{sec:model}
	\subsection{Hamiltonian and dissipative correlations}
	We consider an open chain of three spins, with $\hbar=k_B=1$, described by
	\begin{align}
		H={}&\frac12\sum_{j=1}^{2}\left[J(\sigma_j^x\sigma_{j+1}^x+
		\sigma_j^y\sigma_{j+1}^y)+\Delta\sigma_j^z\sigma_{j+1}^z\right]\nonumber\\
		&+\frac{B_0}{2}\sum_{j=1}^3\sigma_j^z+\frac{\delta}{2}(\sigma_2^z-\sigma_3^z).
		\label{eq:H}
	\end{align}
	Here $J$ and $\Delta$ are transverse and longitudinal interaction energies, respectively, and $B_0>0$ is a reference frequency. The local fields are $(B_0,B_0+\delta,B_0-\delta)$. We take $\sigma^z|0\rangle=|0\rangle$, $\sigma^z|1\rangle=-|1\rangle$, and $\sigma^-=|1\rangle\langle0|$. Thus $|0\rangle$ counts as one excitation and has the higher bare energy; raising and lowering refer to excitation number, not necessarily the energy of the interacting Hamiltonian. The transverse exchange matrix element is $J$.
	
	The system evolves according to a Gorini--Kossakowski--Lindblad--Sudarshan (GKLS) master equation with a time-independent generator $\Lio$ \cite{GKS,Lindblad}:
	\begin{equation}
		\begin{aligned}\dot\rho=\Lio\rho={}&-i[H,\rho]+\D_L\rho+\D_R\rho\\ &+\D_C(\chi)\rho.\end{aligned}
		\label{eq:master}
	\end{equation}
	where $\mathcal D[A]\rho=A\rho A^\dagger-\{A^\dagger A,\rho\}/2$. The left and right reservoirs act on spins 1 and 3, respectively, with
	\begin{equation}
		\D_\nu=\gamma_\nu\big[(n+1)\mathcal D[A_\nu]+n\mathcal D[A_\nu^\dagger]\big],
	\end{equation}
	where $A_L=\sigma_1^-$, $A_R=\sigma_3^-$ and $n=(e^{B_0/T}-1)^{-1}$. All reservoirs have the same finite positive temperature parameter $T$; rates are nonnegative. The central reservoir couples spins 2 and 3 with correlation coefficient $0\le\chi\le1$. Correlations between dissipative channels can be encoded in off-diagonal elements of the Kossakowski matrix \cite{GKS,Lehmberg}. Here we adopt the effective parametrization with excitation-lowering and excitation-raising matrices $(n+1)K_C$ and $nK_C$, respectively:
	\begin{equation}
		K_C=\gamma_C\begin{pmatrix}1&\chi\\\chi&1\end{pmatrix}.
		\label{eq:K}
	\end{equation}
	Its diagonalization yields the normalized jump operators $A_\pm=(\sigma_2^-\pm\sigma_3^-)/\sqrt2$ and
	\begin{align}
		\D_C(\chi)={}&\gamma_C\sum_{s=\pm1}(1+s\chi)
		\big[(n+1)\mathcal D[A_s]\nonumber\\
		&\hspace{27mm}+n\mathcal D[A_s^\dagger]\big].
		\label{eq:central}
	\end{align}
	For $\chi=0$ this is the sum of independent local channels with rate $\gamma_C$ on each of spins 2 and 3. For $\chi=1$, it equals the collective dissipator with unnormalized lowering operator $\sigma_2^-+\sigma_3^-$. The trace of $K_C$ and both diagonal coefficients are unchanged by $\chi$; the symmetric and antisymmetric strengths are redistributed. This fixes the local self terms, not the total jump-event rate of an arbitrary state. The central reservoir is absent when $\gamma_C=0$. Positivity follows from the eigenvalues $\gamma_C(1\pm\chi)$.
	
	An effective realization combines two independent local channels on sites 2 and 3, each with rate $\gamma_{\rm loc}$, and a common channel with jump $\sigma_2^-+\sigma_3^-$ and rate $\gamma_{\rm com}$. Their Kossakowski matrices add as $K_C=\gamma_{\rm loc}I_2+\gamma_{\rm com}\left(\begin{smallmatrix}1&1\\1&1\end{smallmatrix}\right)$. Choosing $\gamma_{\rm loc}=\gamma_C(1-\chi)$ and $\gamma_{\rm com}=\gamma_C\chi$ reproduces Eq.~(\ref{eq:K}) exactly, provided the channels have the same effective absorption-to-emission ratio. The fixed diagonal coefficients represent a controlled redistribution, not a symmetry constraint.
	
	Equations~(\ref{eq:master})--(\ref{eq:central}) define a completely positive, trace-preserving (CPTP) Markovian model. They are intended as an effective reservoir-engineering description. The jumps and occupation factors refer to the bare field Hamiltonian $H_0=(B_0/2)\sum_j\sigma_j^z$, not to the Bohr frequencies of $H$. A microscopic description of passive thermal reservoirs would require frequency-dependent rates, thermal detailed balance, a consistent secular approximation and possible reservoir-induced Hamiltonian corrections \cite{CattaneoBath,LocalGlobal,Levy}. Even an approximately flat bath spectral density over the relevant positive transition frequencies does not remove the frequency dependence of the Bose occupation factors or, by itself, justify bare ladder jumps in place of the energy-resolved jump operators. Moreover, lowering the excitation number need not lower the interacting energy: at $J=\Delta=0.5B_0$ and $\delta=0$, the eigenstate $|u\rangle=(|011\rangle-2|101\rangle+|110\rangle)/\sqrt6$ has energy $-1.5B_0$, whereas $|111\rangle$ has energy $-B_0$. The action $\sigma_1^-|u\rangle=|111\rangle/\sqrt6$ thus increases the energy by $0.5B_0$ while removing one excitation. At the working interaction strengths, no controlled microscopic equilibrium approximation is asserted. Engineered or repeated-interaction channels can instead target such effective generators \cite{Barra}; a concrete microscopic implementation is beyond our scope. Equal temperature parameters therefore do not imply Gibbs equilibrium with respect to $H$.
	
	\subsection{Common stationary state and convergence}
	Define the excitation-number operator $N=\sum_j(I+\sigma_j^z)/2$ and $r=e^{-B_0/T}$. Since $[H,N]=0$ and $[N,A]=-A$ for every lowering jump, the state
	\begin{equation}
		\ssrho=\frac{r^N}{(1+r)^3}=\tau^{\otimes3},\qquad
		\tau=\frac{1}{1+r}\begin{pmatrix}r&0\\0&1\end{pmatrix}
		\label{eq:steady}
	\end{equation}
	is stationary. Indeed $A\ssrho=r\ssrho A$, $A^\dagger\ssrho=r^{-1}\ssrho A^\dagger$, and the products $A^\dagger A$ and $AA^\dagger$ commute with $\ssrho$. Thus
	\begin{align}
		&\big[(n+1)\mathcal D[A]+n\mathcal D[A^\dagger]\big]\ssrho\nonumber\\
		&=\ssrho\big[((n+1)r-n)AA^\dagger\nonumber\\
		&\hspace{12mm}+(nr^{-1}-n-1)A^\dagger A\big]=0,
	\end{align}
	using $r=n/(n+1)$. The Hamiltonian commutator also vanishes. Equation~(\ref{eq:steady}) is independent of $\chi$, $\delta$, $J$, $\Delta$, and the rates, at fixed $B_0/T$. It is full rank for finite positive $T$.
	
	For $\gamma_L,\gamma_R>0$ and finite positive $T$, this stationary state is unique and globally attractive for every $\chi\in[0,1]$ if and only if $J\ne0$ or $\gamma_C>0$. A proof is given in Appendix~\ref{app:proof}. Hence zero is simple and all other eigenvalues have strictly negative real parts. If $J=\gamma_C=0$, the second spin population is conserved and the stationary state is not unique. These conclusions do not establish a uniform gap bound over singular parameter limits. The state in Eq.~(\ref{eq:steady}) is $e^{-H_0/T}/\tr(e^{-H_0/T})$ and generally differs from $e^{-H/T}/\tr(e^{-H/T})$.
	
	\subsection{Symmetry sectors and decay rates}
	Let $\mathcal Q X=[N,X]$. The lowering and raising jumps acquire opposite phases under $U_\phi=e^{i\phi N}$, which cancel in their dissipators, while $H$ is invariant. Therefore $[\Lio,\mathcal Q]=0$. The basis operators $|a\rangle\langle b|$ have charge $q=N_a-N_b$, where $N_a$ denotes the excitation count of the computational basis vector. The seven sectors $q=-3,\ldots,3$ have dimensions $d_q=\binom{6}{3+q}$, namely $1,6,15,20,15,6,1$. Hermiticity preservation relates the spectra at $q$ and $-q$ by complex conjugation. This is an operator-space symmetry, not conservation of $\langle N\rangle$.
	
	At $\delta=0$, the Hamiltonian is reflection symmetric, but the active central channel on sites 2 and 3 breaks this symmetry even for equal boundary rates. For example, with $\mathcal R$ denoting reflection conjugation, $[\Lio,\mathcal R]I=\gamma_C(\sigma_1^z-\sigma_3^z)$ at equal boundary rates. Global spin inversion is broken by the field and the unequal raising and lowering rates. Full spin-rotation covariance is absent even in the rotating frame: $\Lio I=-\sum_j k_j\sigma_j^z$, where $(k_1,k_2,k_3)=(\gamma_L,\gamma_C,\gamma_R+\gamma_C)$, is not invariant under transverse rotations. The isotropic interaction's multiplets do not imply exact $SU(2)$ sectors of the full Liouvillian.
	
	In the following gap and relaxation analysis we restrict the three-spin model to the regime of a unique globally attractive stationary state specified above. Write $\Lio_q$ for the restriction of $\Lio$ to charge $q$ and define
	\begin{equation}
		\begin{aligned}
			g_q&=-\max_{\lambda\in\operatorname{spec}(\Lio_q),\,\lambda\ne0}\Re\lambda,\\
			g_{\Lio}&=\min_{q=0,1,2,3}g_q.
		\end{aligned}
		\label{eq:gaps}
	\end{equation}
	The stationary mode belongs to $q=0$. At the excluded nonunique point $J=\gamma_C=0$, a gap defined by discarding all zero eigenvalues would not characterize convergence to a common stationary state. The neutral sector includes populations and coherences between states with equal excitation count; it is not simply a population subspace. A state commuting with $N$ evolves exclusively in this sector. Conversely, a perturbation of $\ssrho$ confined to $q=\pm1$ evolves without a neutral-sector deviation. The inverse global gap characterizes the slowest asymptotic exponential scale; it need not be the threshold relaxation time for a chosen preparation.
	
	\section{Charge-resolved spectral sum rule}\label{sec:sum}
	Consider $m$ spin-$1/2$ sites with Hamiltonian
	\begin{align}
		H={}&\frac12\sum_{i<j}\left[J_{ij}(\sigma_i^x\sigma_j^x+\sigma_i^y\sigma_j^y)
		+\Delta_{ij}\sigma_i^z\sigma_j^z\right]\nonumber\\
		&+\frac12\sum_j B_j\sigma_j^z,
		\label{eq:networkH}
	\end{align}
	where the couplings and local fields are real and the interaction graph is arbitrary. Let $K^-$ and $K^+$ be real symmetric positive-semidefinite Kossakowski matrices, including all rate and occupation factors. For either sign, the dissipator is
	\begin{equation}
		\D^{\pm}X=\sum_{ij}K^\pm_{ij}\left(\sigma_i^\pm X\sigma_j^\mp-\tfrac12\{\sigma_j^\mp\sigma_i^\pm,X\}\right).
	\end{equation}
	With $N=\sum_j(I+\sigma_j^z)/2$, the generator preserves the sectors $\mathcal V_q$ of $[N,\cdot]$, with $q=-m,\ldots,m$. Counting operator pairs with excitation-number difference $q$ gives
	\begin{equation}
		d_q=\sum_{k}\binom{m}{k+q}\binom{m}{k}=\binom{2m}{m+q},
	\end{equation}
	where binomial coefficients outside their natural range vanish.
	
	\textit{Spectral sum rule.} Define $G=\tfrac12\tr(K^-+K^+)$ and $\bar B=m^{-1}\sum_j B_j$. Then
	\begin{equation}
		\boxed{\tr_{\mathcal V_q}\Lio_q=-d_q(G+iq\bar B).}
		\label{eq:networktrace}
	\end{equation}
	The trace here is the matrix trace of the restricted superoperator, not the trace of a density operator. In particular,
	\begin{equation}
		\frac{1}{d_q}\sum_{k=1}^{d_q}[-\Re\lambda_{qk}]=G,
		\label{eq:meanrate}
	\end{equation}
	with algebraic multiplicities, including any stationary zeros. Neither uniqueness of a stationary state nor equal temperatures is assumed.
	
	\textit{Proof.} In the orthonormal matrix-unit basis $E_{uv}=|u\rangle\langle v|$ of $\mathcal V_q$, let $p_j(u)=\langle u|\sigma_j^+\sigma_j^-|u\rangle$. The diagonal element of $\mathcal D[\sigma_j^-]$ is $-[p_j(u)+p_j(v)]/2$, since its jump term changes the bit strings or vanishes. The corresponding raising diagonal is $-[2-p_j(u)-p_j(v)]/2$. The involution $(u,v)\mapsto(\bar v,\bar u)$, where $\bar u$ flips every bit of $u$, is a bijection within the sector. It maps the sum of the two occupations to its complement $2-p_j(u)-p_j(v)$, so its mean is one. Every local lowering or raising dissipator thus has trace $-d_q/2$. For $i\ne j$, the intersite jump term changes the matrix unit, and each nonzero anticommutator term exchanges excitations on one side, so all such diagonal elements vanish. The dissipative trace is consequently $-d_qG$.
	
	The Hamiltonian contribution to the diagonal is $-i(H_{uu}-H_{vv})$. Transverse exchange has zero diagonal. Ising energies are unchanged by bit complementation; the same involution reverses their difference and cancels their contribution to the trace. Finally, each pair satisfies $\sum_j[p_j(u)-p_j(v)]=q$. The set of pairs is invariant under simultaneous permutation of sites, whether or not the generator is. Each site therefore has mean excitation difference $q/m$, giving the field contribution $-id_qq\bar B$. This proves Eq.~(\ref{eq:networktrace}). $\hfill\square$
	
	For comparison, in Hilbert dimension $d=2^m$ the full Liouvillian trace obeys the general matrix identity
	\begin{equation}
		\tr_{\rm L}\Lio=\sum_\mu\left[|\tr L_\mu|^2-d\,\tr(L_\mu^\dagger L_\mu)\right],
	\end{equation}
	where $L_\mu$ are rate-weighted jumps. In the present class this yields $-4^mG$. Equation~(\ref{eq:networktrace}) resolves that global trace into $2m+1$ separate identities. Varying off-diagonal Kossakowski elements at fixed trace forces compensating changes of decay rates \emph{within each sector}; the signs of the individual gap responses are not fixed by the sum rule. The result is not a consequence of $U(1)$ covariance alone. For instance, correlated dephasing generated by $\sigma_2^z,\sigma_3^z$ with matrix~(\ref{eq:K}) contributes $-4\gamma_C(1+\chi)$ to the one-dimensional highest-charge block, although it preserves the same symmetry. When $K^+=rK^-$ with $0<r<1$, the product state proportional to $r^N$ is stationary; uniqueness requires additional conditions.
	
	\subsection{Consequences for the three-spin model}
	For Eq.~(\ref{eq:master}), $G=(2n+1)(\gamma_L+\gamma_R+2\gamma_C)/2$ and $\bar B=B_0$. In particular, $q=3$ has the single basis operator $|000\rangle\langle111|$ and eigenvalue
	\begin{equation}
		\lambda_3=-3iB_0-G,\qquad g_3=G.
		\label{eq:q3}
	\end{equation}
	The rate is independent of $\chi,J,\Delta,\delta$ at fixed occupation and bare rates. For all sectors,
	\begin{equation}
		\tr_{\mathcal V_q}\Lio_q=-d_q(g_3+iqB_0).
		\label{eq:fulltrace}
	\end{equation}
	Whenever the stationary state is unique and globally attractive, the gap is the smallest nonstationary decay rate in its sector. For $q\ne0$ the mean of all $d_q$ rates is $G$, so $g_q\le G$. In the neutral sector the stationary zero is excluded; the remaining 19 rates sum to $20G$, so $g_0\le d_0G/(d_0-1)=(20/19)G$. Hence $g_1,g_2\le g_3=G$, and $|q|=3$ cannot be the sole absolute-charge sector setting the global gap. This argument does not impose $g_0\le g_3$.
	
	Define $\mathcal C$ by $\D_C(\chi)=\D_C(0)+\gamma_C\chi\mathcal C$; for $a=\sigma_2^-$ and $b=\sigma_3^-$ its emission part (weighted by $n+1$) is
	\begin{equation}
		aXb^\dagger+bXa^\dagger-\tfrac12\{a^\dagger b+b^\dagger a,X\},
		\label{eq:cross}
	\end{equation}
	with the raising expression weighted by $n$. This definition also applies at $\gamma_C=0$. As follows directly from the intersite trace calculation,
	\begin{equation}
		\tr_{\mathcal V_q}\mathcal C_q=0,\qquad
		\partial_\chi\sum_k\Re\lambda_{qk}=0.
		\label{eq:sumrule}
	\end{equation}
	These identities are exact at arbitrary rates. We next examine how the spectrum changes under this constraint in the three-spin system.
	
	\subsection{Finite-time constraint on relaxation control}\label{sec:volume}
	The sum rule also constrains finite-time evolution, beyond the spectrum of the generator. Let $\Phi(t)=e^{t\Lio}$ and suppose the stationary state $\ssrho$ is faithful. For $q>0$ define the real space of Hermitian deviations $\mathcal W_q=\{X+X^\dagger:X\in\mathcal V_q\}$, of dimension $2d_q$. For $q=0$ let $\mathcal W_0$ be the traceless Hermitian part of $\mathcal V_0$, of dimension $d_0-1$. These spaces are invariant because the evolution preserves charge, Hermiticity, and trace. The real determinant on $\mathcal W_q$ is the squared modulus of the complex determinant on $\mathcal V_q$ for $q>0$. For $q=0$, trace preservation gives the identity map on the one-dimensional quotient by the traceless neutral block. Equivalently, one can split off a normalized neutral stationary state obtained by charge averaging. Removing that direction leaves the determinant unchanged. Equation~(\ref{eq:networktrace}) and $\det e^A=e^{\tr A}$ thus give
	\begin{equation}
		\det_{\mathbb R}\left.\Phi(t)\right|_{\mathcal W_q}=
		\begin{cases}
			e^{-d_0Gt},&q=0,\\
			e^{-2d_qGt},&q>0.
		\end{cases}\label{eq:vol}
	\end{equation}
	The volume contraction in each real deviation space is independent of the correlations at fixed $G$, without any diagonalizability assumption. This is a charge-resolved version of the determinant-based volume description of dissipative dynamics \cite{Lorenzo,Dive}.
	
	Consider two generators from the stated class with the same $G$, charge decomposition, and faithful stationary state. Denote their finite-time maps restricted to $\mathcal W_q$ by $A$ and $B$. Suppose $\|BX\|_1\leq\|AX\|_1$ for every $X\in\mathcal W_q$. Since $A$ is invertible at finite time, the map $BA^{-1}$ sends the trace-norm unit ball into itself. Equation~(\ref{eq:vol}) gives $|\det_{\mathbb R}(BA^{-1})|=1$. The image of the ball is compact and convex with the same volume; a proper inclusion would imply a strictly smaller volume. Consequently the image equals the ball, and $BA^{-1}$ is an isometry of the restricted trace norm. The assumed inequality must therefore be an equality for every $X$.
	
	Because $\ssrho$ is faithful, any Hermitian traceless direction $X$ represents a physical initial deviation after sufficiently small rescaling, $\rho(0)=\ssrho+\alpha X$. We obtain the following finite-time constraint: if changing the generator strictly reduces the trace distance to the common stationary state for one preparation in $\ssrho+\mathcal W_q$ at a specified finite time, another physical preparation in the same affine subspace must have a strictly larger trace distance at that time. The comparison is between the same initial state under both generators, not between different initial distances. This result constrains the entire family of preparations within a sector rather than only the slowest eigenvalue. It does not imply a corresponding ordering at every threshold time, nor does it quantify the size of the compensating worsening. Explicit physical examples are given in the Supplemental Material. Unlike a global volume constraint alone, Eq.~(\ref{eq:vol}) requires compensation within the affected charge subspace.
	
	\section{Selective spectral-gap control}\label{sec:results}
	\subsection{Numerical implementation}
	We express energies and decay rates in units of $B_0$ and time in units of $B_0^{-1}$. We choose $B_0=T=1$, $J=\Delta=0.5$ and $\gamma_L=\gamma_R=\gamma_C=0.01$, unless stated otherwise. This reference Hamiltonian is isotropic, and anisotropy is examined separately below. With column-wise vectorization, the matrix of the generator is
	\begin{align}
		\mathbf L={}&-i(I\otimes H-H^T\otimes I)\nonumber\\
		&+\sum_\mu\big[L_\mu^*\otimes L_\mu-\tfrac12 I\otimes L_\mu^\dagger L_\mu\nonumber\\
		&\hspace{23mm}-\tfrac12(L_\mu^\dagger L_\mu)^T\otimes I\big],
		\label{eq:vec}
	\end{align}
	where $L_\mu$ includes the square root of its rate. The Hilbert-space dimension is 8 and the Liouville-space dimension is 64, so no truncation is needed. The spectra of the charge blocks are computed directly using dense eigensolvers (\texttt{scipy.linalg.eig}, complex LAPACK \texttt{ZGEEV}); the stationary zero is identified by a modulus threshold of $10^{-10}$, checked against the isolated nonzero spectrum. The eigensolver itself has no user-adjustable tolerance. A grid of 101 values of $\delta\in[-0.5,0.5]$ and 101 values of $\chi\in[0,1]$ is used. Appendix~\ref{app:num} summarizes numerical verification.
	
	\begin{table}[b]
		\caption{Sector gaps at $\delta=0$, $T=B_0=1$, $J=\Delta=0.5$ and boundary rates $0.01$. For independent and collective central dissipation, $\gamma_C=0.01$; for boundary-only, $\gamma_C=0$.}\label{tab:gaps}
		\begin{ruledtabular}
			\begin{tabular}{lccc}
				& Boundary-only & $\chi=0$ & $\chi=1$\\
				\hline
				$g_0$ & 0.00926985 & 0.02776161 & 0.01694115\\
				$g_1$ & 0.00674782 & 0.01436583 & 0.01576356\\
				$g_2$ & 0.01442627 & 0.02885080 & 0.03017580\\
				$g_3$ & 0.02163953 & 0.04327907 & 0.04327907\\
				$g_{\Lio}$ & 0.00674782 & 0.01436583 & 0.01576356
			\end{tabular}
		\end{ruledtabular}
	\end{table}
	
	\begin{figure*}[t]
		\centering\includegraphics[width=0.92\textwidth]{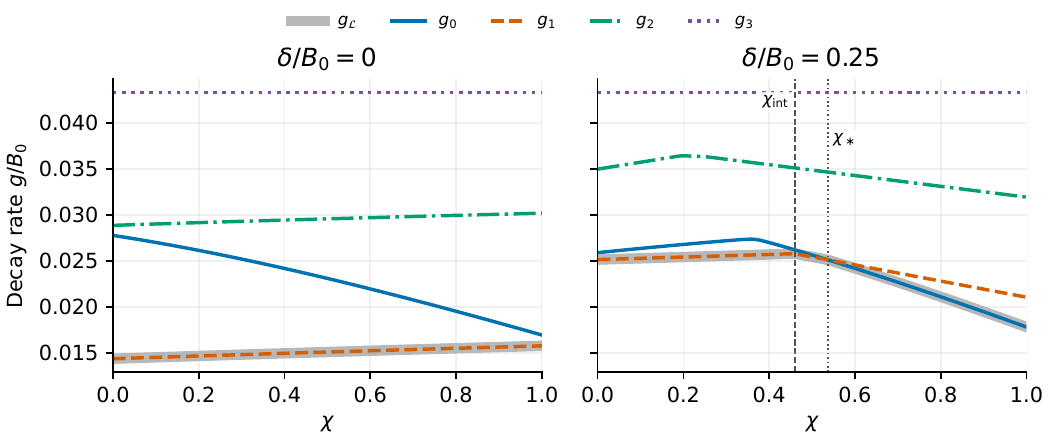}
		\caption{Symmetry-resolved gaps as a function of dissipative correlation at (left) $\delta=0$ and (right) $\delta=0.25$. The broad gray line shows the lower envelope $g_{\Lio}$. All rates are 0.01, $B_0=T=1$ and $J=\Delta=0.5$. The vertical markers indicate the intra-sector branch switch and the inter-sector gap crossing, respectively.}\label{fig:chi}
	\end{figure*}
	\subsection{Opposite responses and change of the slow sector}
	Table~\ref{tab:gaps} compares three dissipative configurations at zero detuning. Adding independent central dissipation increases every sector gap relative to boundary-only dissipation. The effect of correlating the central dissipation at fixed self terms is qualitatively different: $g_0$ decreases by $39.0\%$, whereas $g_1$ increases by $9.7\%$. The global gap increases at this point because it is set by $q=\pm1$. The exact independence of $g_3$ follows from Eq.~(\ref{eq:q3}).
	
	Figure~\ref{fig:chi} shows that the two endpoints are part of a continuous response. At $\delta=0$ the signs of the local slopes can be checked directly. At a simple leading eigenvalue $\lambda_q$ with right and left eigenvectors $v_q,u_q$,
	\begin{equation}
		\partial_\chi g_q=-\gamma_C\Re\frac{u_q^\dagger\mathbf C_q v_q}{u_q^\dagger v_q}.
		\label{eq:slope}
	\end{equation}
	This follows by differentiating the eigenvalue equation and is valid while the same eigenvalue (or a conjugate pair with the same real part) determines the sector gap. At $\chi=0.5,\delta=0$, the simple leading eigenvalues in $q=0$ and $q=1$ are approximately $-0.02308703$ and $-0.01509316-0.99997386i$. Equation~(\ref{eq:slope}) yields slopes $-0.01113901$ and $+0.00139322$, respectively. Centered finite differences with step $10^{-4}$ provide a numerical check of the derivatives (agreement at the $10^{-10}$ level). The leading modes are isolated in real part at this point, so their signs persist in a neighborhood by continuity. The opposite response is therefore not limited to a comparison of two isolated endpoints. At 1001 equally spaced values of $\chi\in[0,1]$ at $\delta=0$, the computed derivatives remain negative for $g_0$ and positive for $g_1$; the sampled ranges are reported in the Supplemental Material. At $\chi=0$ the one-sided slopes of $(g_0,g_1)$ are approximately $(-0.00711200,0.00152214)$, and at $\chi=1$ they are $(-0.01321848,0.00129125)$. This finite sampling does not establish monotonicity at every point of the interval.
	
	For fixed boundary rates $0.01$ and zero detuning, the expansion about the boundary-only limit gives $g_0=g_0^{(b)}+\gamma_C(2.053735-0.841808\chi)+O(\gamma_C^2)$ and $g_1=g_1^{(b)}+\gamma_C(0.812176+0.124557\chi)+O(\gamma_C^2)$, where the boundary-only gaps are listed in Table~\ref{tab:gaps}. The constant coefficients are the first-order gap sensitivities to the independent central channels at $\chi=0$, and the coefficients multiplying $\chi$ are the additional sensitivities to their cross terms, all evaluated at the boundary-only generator. They are mode-dependent derivatives, not channel probabilities. Thus the opposite response also persists locally for sufficiently small positive $\gamma_C$; equality of all three rates is not essential. The trace constraint~(\ref{eq:sumrule}) requires compensation within each sector, but does not determine the signs of the gap derivatives. At $\chi=0.5$, nine neutral-sector rates increase and ten decrease (one stationary zero is unchanged); eight $q=1$ rates increase and seven decrease. At a switch of competing branches, the gap need not be differentiable.
	
	At $\delta=0.25$ both gap curves have a different shape. In particular, the first-coherence gap is initially smaller than the neutral gap but the ordering reverses at $\chi\simeq0.537444$, where $g_0=g_1\simeq0.02510008$ and the higher-order gaps are larger. Since the two eigenvalues belong to different invariant sectors, equality of their real parts does not imply eigenvector coalescence or an exceptional point. It is an ordinary exchange of the sector setting the lower envelope.
	
	A distinct switch between two leading branches within $q=1$ occurs at $\chi\simeq0.459894$; the two eigenvalues have different imaginary parts. Both switches are marked in Fig.~\ref{fig:chi}.
	
	\begin{figure*}[t]
		\centering\includegraphics[width=0.92\textwidth]{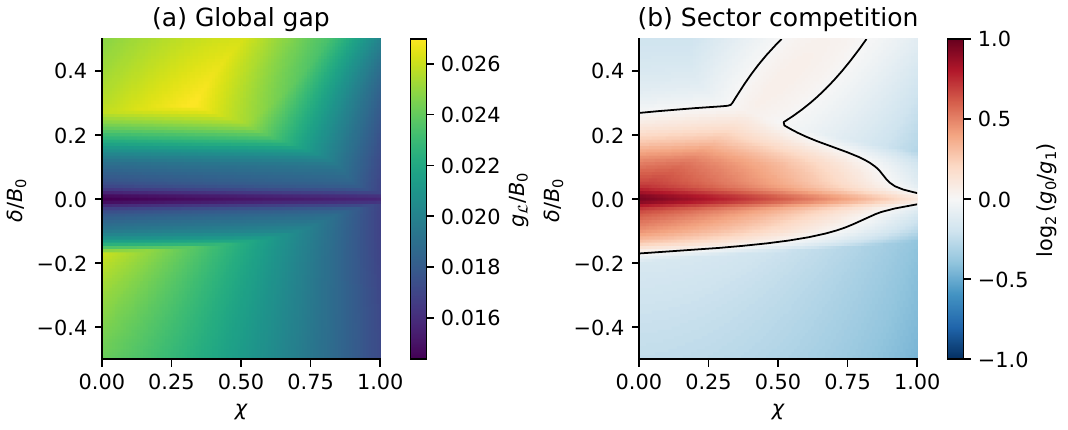}
		\caption{(a) Global gap in the $\chi$--$\delta$ plane. (b) Logarithmic ratio of the neutral and first-coherence gaps; the black contour interpolates the sampled $g_0=g_1$ boundary. Positive values correspond to $g_1<g_0$. Only $q=0$ and $|q|=1$ determine the global gap on this sampled grid. Parameters as in Fig.~\ref{fig:chi}.}\label{fig:map}
	\end{figure*}
	Figure~\ref{fig:map} extends the comparison to both signs of detuning. The global gap is determined by either $q=0$ or $|q|=1$ at all 10,201 sampled points. At 30 of the 101 detuning values, the endpoint changes satisfy $g_0(1)<g_0(0)$ and $g_1(1)>g_1(0)$. Numerical root searches locate the reference-connected interval approximately at $-0.13838<\delta/B_0<0.16153$. We do not infer that these inequalities hold throughout the parameter plane. In particular, at $\delta=0.25$ both endpoint gaps decrease. The map is not generally symmetric under $\delta\mapsto-\delta$ because interchanging the two detuned sites does not preserve the full chain and reservoir architecture. The minimum on this grid is $0.01436583$. More generally, for the fixed positive boundary rates and $J\ne0$, Appendix~\ref{app:proof} excludes gap closure anywhere in this finite parameter rectangle: spectral continuity and compactness imply a strictly positive minimum on the full rectangle. The sampled minimum is not a certified value of that continuous minimum.
	
	\section{Interference and resonant weak-dissipation mechanism}\label{sec:mechanism}
	The central channel can be understood in terms of the pair states $|B\rangle=(|01\rangle+|10\rangle)/\sqrt2$ and $|D\rangle=(|01\rangle-|10\rangle)/\sqrt2$. The symmetric jump and its adjoint annihilate $|D\rangle$, whereas the antisymmetric jump and its adjoint annihilate $|B\rangle$. Increasing $\chi$ transfers strength from the antisymmetric to the symmetric channel. The detuning mixes the pair states through $\delta(|B\rangle\langle D|+\mathrm{H.c.})$. The dark state is not protected by the complete generator, since the local reservoir at site 3 and the interaction with site 1 can take it out of the dark subspace. At $\chi=1$ the symmetric central channel alone leaves a singlet on sites 2 and 3 unaffected, for both excitation-raising and lowering processes. This motivates the singlet preparation in Sec.~\ref{sec:time}; its relaxation in the complete chain is not protected. Thus dark-state protection by one jump is a microscopic ingredient, not a sufficient explanation of the gap of the chain.
	
	To connect this interference to spectral decay rates, consider a common rate scale $\epsilon$ with $\gamma_L=\gamma_R=\gamma_C=\epsilon$ and fixed Hamiltonian and $\chi$. Write $\Lio=\Lio_H+\epsilon\mathcal M(\chi)$ with $\Lio_H=-i[H,\cdot]$. Let $P_{q,\omega}$ project orthogonally in Hilbert--Schmidt space onto the operators $|a\rangle\langle b|$ in sector $q$ for which $E_a-E_b=\omega$, using a simultaneous eigenbasis of $H,N$. For fixed $\delta$ and $\chi$, first-order degenerate perturbation theory gives the eigenvalues emerging from $-i\omega$ as
	\begin{equation}
		\lambda_{q,\omega,k}=-i\omega+\epsilon\mu_{q,\omega,k}+o(\epsilon),
		\label{eq:pert}
	\end{equation}
	where $\mu_{q,\omega,k}$ are the eigenvalues of
	\begin{equation}
		P_{q,\omega}\mathcal M(\chi)P_{q,\omega}\big|_{\operatorname{ran} P_{q,\omega}}.
		\label{eq:proj}
	\end{equation}
	The projection follows by resolving the eigenvalue equation into the resonant eigenspace of the normal generator $\Lio_H$ and its complementary space. Eliminating the complement adds an operator of order $\epsilon^2$ for fixed nonzero frequency separation. Degenerate frequencies must be treated together, rather than assigning independent decay rates to single coherences. This is an asymptotic analysis of the specified generator, not a replacement by a separately derived global thermal master equation.
	
	In the zero-frequency neutral block, for the parameters here, the Hamiltonian is nondegenerate within each excitation-number sector, so the projected generator reduces to a classical population rate matrix in the energy basis. For a transition with $N_a=N_b+1$ define $m_j=\langle b|\sigma_j^-|a\rangle$. The central transition rate for lowering excitation number, divided by $\epsilon$, is
	\begin{equation}
		W_{b\leftarrow a}^{(C)}=(n+1)\left[|m_2|^2+|m_3|^2+2\chi\Re(m_2m_3^*)\right].
		\label{eq:rate}
	\end{equation}
	The reverse (excitation-raising) rate has the factor $n$ instead of $n+1$. These labels do not imply energy ordering with respect to $H$. The local boundary terms add positive rates. This form demonstrates explicitly how central correlations can reinforce some transitions while suppressing others, without changing the stationary population ratios.
	
	For example, at $J=\Delta=0.5$ and $\delta=0$, the normalized one-excitation states
	\begin{align}
		|w\rangle&=(|011\rangle+|101\rangle+|110\rangle)/\sqrt3,\\
		|u\rangle&=(|011\rangle-2|101\rangle+|110\rangle)/\sqrt6
	\end{align}
	are eigenstates of $H$. The corresponding excitation-raising central rates from $|111\rangle$, divided by $\epsilon$, are $n(2+2\chi)/3$ and $n(5-4\chi)/6$, respectively. These illustrate constructive and destructive interference within the same generator. Neither transition alone determines the neutral-sector gap.
	
	The first-coherence sector has a different frequency structure. At the isotropic zero-detuning point the interaction Hamiltonian commutes with total spin raising $S^+=\sum_j\sigma_j^+$, and $[H,S^+]=B_0 S^+$. The eigenspace with $q=1$ and $\omega=B_0$ is five dimensional: the isotropic interaction Hamiltonian has one spin-$3/2$ multiplet and two spin-$1/2$ multiplets, yielding three and two intra-multiplet raising coherences, respectively. The five-dimensional projected dissipator mixes these coherences. Its explicit matrix in the Supplemental Material has trace $-(10+2\chi/3)(2n+1)$, in units of the scaled dissipator $\mathcal M$. The sum rule applies to the full charge sector, not to individual Bohr-frequency projections. The sum of the traces of all such diagonal projections equals the full sector trace, even when off-diagonal blocks couple the projections. The correlation-dependent trace of this five-dimensional cluster is therefore compensated by the traces of the other frequency clusters within $q=1$. The leading $q=1$ branch is connected to this frequency cluster in the weak-dissipation limit. Tracking all 15 eigenvalues across 1001 sampled $\chi$ values at $\delta=0$ reveals no leading-branch switch. At the working rate, the normalized right eigenoperator has more than $99.98\%$ of its squared Hilbert--Schmidt norm in the five-dimensional Bohr subspace throughout the sampled interval; this subspace is not an exact invariant block of the full generator. Detuning and anisotropy modify and can lift the resonance structure, altering the competition among coherent modes. This explains why the reference-point response should not be expected universally.
	
	\begin{figure*}[t]
		\centering\includegraphics[width=0.92\textwidth]{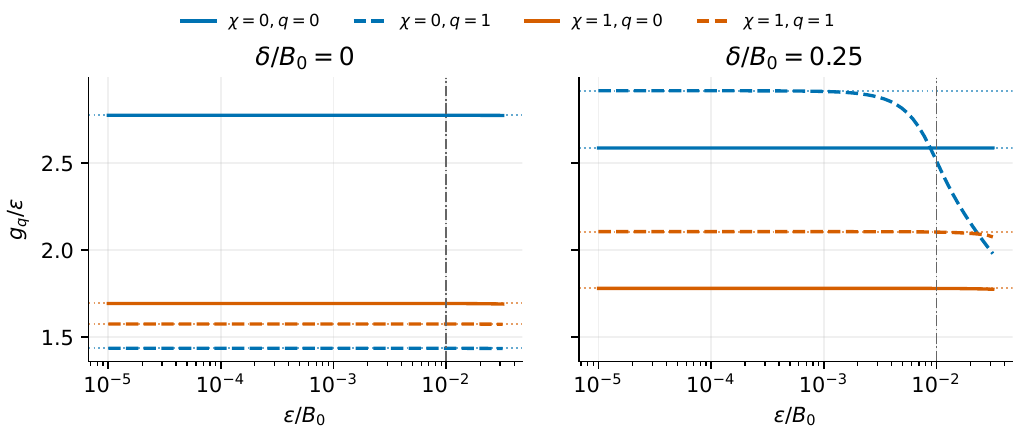}
		\caption{Scaled gaps $g_q/\epsilon$ for $q=0,1$, at equal rates $\epsilon$ and two detunings. Solid and dashed curves are obtained from the full Liouvillian, dotted horizontal lines from the projected weak-dissipation generator [Eq.~(\ref{eq:proj})]. The vertical marker denotes the working rate $\epsilon=0.01$; the weak-rate limit agrees in both sectors; the approximation can become inaccurate at finite rates near close Bohr frequencies.}\label{fig:weak}
	\end{figure*}
	Figure~\ref{fig:weak} compares the projected weak-dissipation results with the full generator. At $\delta=0$, the limiting scaled gaps $(g_0,g_1)/\epsilon$ are $(2.776257,1.436732)$ at $\chi=0$ and $(1.694488,1.576543)$ at $\chi=1$. They reproduce the opposite response already at first order, and approximate the exact gaps at $\epsilon=0.01$ with relative errors below $0.03\%$. At $\delta=0.25,\chi=0$, the weak-rate prediction for $g_1/\epsilon$ is $2.916889$, whereas the exact value at $\epsilon=0.01$ is $2.513230$. The smallest distinct Bohr-frequency separation in $q=1$ at this detuning is about $0.02328$, compared with $0.5$ at $\delta=0$. Thus weak-rate expansion is not uniform near close frequencies, and the full spectra must be retained at the working rate. All limiting coefficients agree with full diagonalization at $\epsilon=10^{-5}$ to within $4\times10^{-7}$ for the cases shown.
	
	The higher-order structure also explains the precision at resonance. In a real operator basis, $\mathbf L=-i\mathbf W+\epsilon\mathbf M$ with real $\mathbf W,\mathbf M$. For a simple real eigenvalue of the projected dissipator, the local analytic eigenvalue branch satisfies $\lambda(-\epsilon)=-\lambda(\epsilon)^*$; negative $\epsilon$ here is only a formal continuation. Even-order coefficients are purely imaginary, so the first possible correction to its decay rate is cubic. At $\chi=0.5$ and $\delta=0$, first-order slopes are $-0.01113699$ and $0.00139369$, compared with exact slopes $-0.01113901$ and $0.00139322$. Explicit cubic corrections, derived in the Supplemental Material, reduce gap errors from order $10^{-6}$ to order $10^{-9}$ at this point. At $\delta=0.25,\chi=0$, the cubic estimate for $g_1$ is $0.02536776$, compared with the first-order $0.02916889$ and exact $0.02513230$. The remaining absolute error is about $2.35\times10^{-4}$. At this detuning the smallest distinct Bohr-frequency separation ($0.02328$) is comparable to the working rate scale $\epsilon=0.01$; small denominators in the complementary-space resolvent enhance higher-order terms. The cubic correction improves the estimate but does not guarantee uniform accuracy near close frequencies. The full spectrum, rather than a truncated expansion, is used for all finite-rate results. Related weak-dissipation analysis is discussed in Ref.~\cite{MoriWeak}.
	
	\begin{figure}[t]
		\centering\includegraphics[width=\columnwidth]{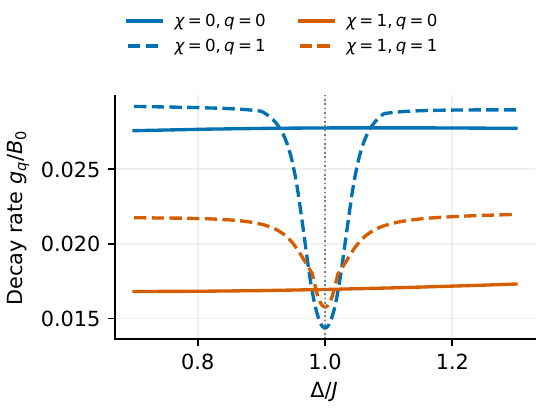}
		\caption{Influence of longitudinal interaction strength at $\delta=0$, $J=0.5$, and all rates 0.01. The correlation-induced increase of $g_1$ is restricted to a vicinity of the isotropic point; outside it, different coherence modes may dominate.}\label{fig:anis}
	\end{figure}
	\begin{figure*}[t]
		\centering\includegraphics[width=0.92\textwidth]{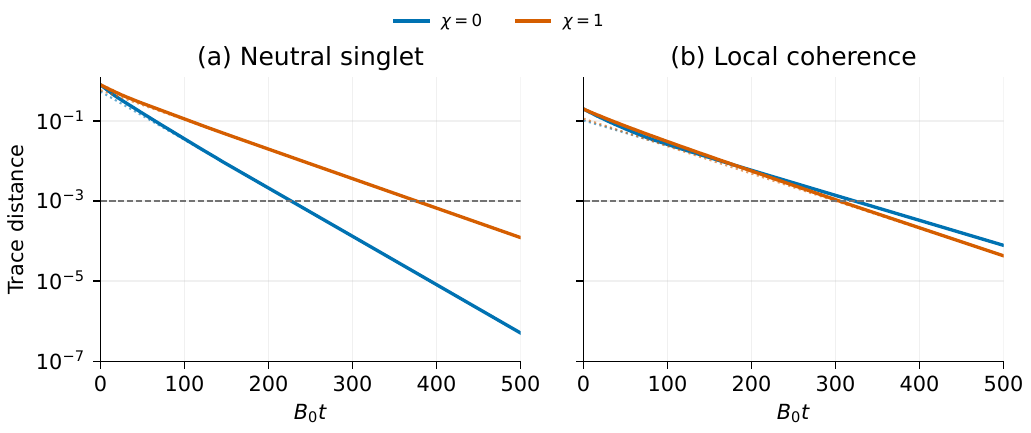}
		\caption{Trace-distance relaxation at $\delta=0$ for (a) a singlet preparation in the neutral sector and (b) a local coherence perturbation in sectors $q=\pm1$. Solid curves show the exact finite-dimensional evolution; dotted lines are $D(t_f)\exp[-g_q(t-t_f)]$, with $q=0,1$ respectively and $B_0t_f=500$ (not fitted). The horizontal dashed guide marks $D=10^{-3}$. Parameters as in Fig.~\ref{fig:chi}.}\label{fig:time}
	\end{figure*}
	As an additional control, Fig.~\ref{fig:anis} varies $\Delta/J$ at $\delta=0$. For example, at $\Delta=0.4$ the first-coherence gap decreases from $0.029124$ to $0.021696$ when $\chi$ changes from 0 to 1. Numerical root searches of $g_1(\chi=1)-g_1(\chi=0)$ as a function of $\Delta/J$ locate the two boundaries of the reference-connected enhancement interval at approximately $0.97389$ and $1.02603$. This interval is specific to $\delta=0$ and the remaining reference parameters. At nonzero detuning the scan in Fig.~\ref{fig:map} tests the endpoint response at $\Delta=J$; the boundaries of an anisotropy interval at general detuning are not determined here. The increase of $g_1$ at $\Delta=J$ is thus a resonance-sensitive feature, not a generic consequence of a collective reservoir. These calculations identify the roles of transition interference and the Hamiltonian frequency structure in selecting the slow eigenoperators. The sum rule constrains the redistribution of decay rates but does not predict the signs of individual gap changes; the opposite responses reported here follow from the model-specific spectral analysis.

	\subsection{Channel-resolved response and parameter dependence}
	To quantify the interference mechanism beyond individual transition rates, define $\mathcal M_\pm=(n+1)\D[A_\pm]+n\D[A_\pm^\dagger]$. With the left and right eigenvectors $u_q,v_q$ of a simple leading branch, let
	\begin{align}
		S_q^\pm&=\Re\frac{u_q^\dagger\mathcal M_{\pm,q}v_q}{u_q^\dagger v_q},\\
		\partial_\chi g_q&=-\gamma_C(S_q^+-S_q^-).\label{eq:channel_response}
	\end{align}
	At the isotropic reference point with $\chi=0.5$, the pairs $(S_q^+,S_q^-)$ are $(-0.362803,-1.476704)$ for $q=0$ and $(-0.439834,-0.300512)$ for $q=1$. Thus increasing the symmetric-channel coefficient makes a positive contribution to both gap derivatives, but decreasing the antisymmetric-channel coefficient outweighs that contribution only for the neutral mode. These biorthogonal matrix elements are sensitivities, not probabilities or independent transition rates. The corresponding right eigenoperators have $99.9984\%$ of their squared Hilbert--Schmidt norm in the neutral population subspace and $99.9899\%$ in the resonant coherence cluster, respectively. Their dominant components and the independent finite-difference checks are given in the Supplemental Material.
	
	To test the parameter dependence beyond anisotropy and detuning, we compared endpoint gap changes for $T=0.5,1,2$ and $\gamma_C/\gamma_b=0.5,1,2$, where $\gamma_b=\gamma_L=\gamma_R=0.01$, at the isotropic zero-detuning point. In these nine combinations the neutral gap decreases in every case. The first-coherence gap increases at $T=1,2$ but decreases at $T=0.5$. For equal rates at $T=0.5$, the dominant $q=1$ branch changes near $\chi=0.330948$ between eigenvalues with imaginary parts close to $-B_0$ and $B_0/2$, respectively. This illustrates how competition between different Bohr-frequency clusters can change the gap response even with the same Hamiltonian. These representative comparisons (tabulated in the Supplemental Material) are not a full robustness map or evidence of universal monotonicity.
	
	\section{Consequences for transient relaxation}\label{sec:time}
	We now compare time evolution from two explicit physical preparations with the same stationary target~(\ref{eq:steady}). The first is
	\begin{equation}
		\rho_D(0)=\tau_1\otimes|D\rangle_{23}\langle D|,
	\end{equation}
	which lies in the neutral sector. The second is a single-spin coherence perturbation,
	\begin{equation}
		\rho_X(0)=\tau_1\otimes(\tau_2+0.2\sigma^x)\otimes\tau_3,
	\end{equation}
	where the tensor factors denote local two-dimensional matrices (the Pauli matrix in the middle factor acts only on that factor). This is a valid density operator: the middle factor has unit trace and determinant $r/(1+r)^2-0.04>0$ at $T=B_0=1$. Its deviation from $\ssrho$ has only charges $q=\pm1$. Thus each initial deviation is confined to a different invariant sector. We compute the trace distance
	\begin{equation}
		D(t)=\tfrac12\|e^{t\Lio}\rho(0)-\ssrho\|_1,
		\qquad t_\eta=\inf\{t\ge0:D(t)\le\eta\}.
		\label{eq:dist}
	\end{equation}
	Contractivity under the CPTP semigroup implies that $D(t)$ cannot increase, although its instantaneous decay rate can vary. We use the reference point $\delta=0$ and $\eta=10^{-3}$, comparing $\chi=0,1$.
	
	\begin{table}[t]
		\caption{Continuous first threshold times $B_0t_\eta$ at $\eta=10^{-3}$, obtained by numerical root finding of the trace distance. Parameters as in Fig.~\ref{fig:time}.}\label{tab:time}
		\begin{ruledtabular}
			\begin{tabular}{lccc}
				Initial state & $D(0)$ & $\chi=0$ & $\chi=1$\\
				\hline
				$\rho_D$ & 0.803388 & 227.28 & 376.58\\
				$\rho_X$ & 0.200000 & 323.43 & 305.00
			\end{tabular}
		\end{ruledtabular}
	\end{table}
	Figure~\ref{fig:time} shows contrasting relaxation behavior at the chosen trace-distance threshold (Table~\ref{tab:time}): the continuous time increases by approximately $65.7\%$ for $\rho_D$ and decreases by $5.7\%$ for $\rho_X$. Each comparison uses the same initial and final states. With unit Hilbert--Schmidt-normalized right eigenoperators, the absolute leading-mode coefficients are $0.4972,0.5874$ for the neutral preparation and $0.0723,0.0711$ for the positive-charge component of the coherence preparation, in the independent and collective cases respectively. The coefficients are biorthogonal expansion amplitudes, not probabilities. Retaining only the leading conjugate pair for $\rho_X$ at $\chi=1$ predicts a threshold time of $294.82$, versus $305.00$ from the full evolution, showing the role of other modes at finite times.
	
	The ordering is not universal across thresholds or distance measures. For $\rho_X$ at $\eta=10^{-2}$, the trace-distance times are $164.12$ and $166.06$, respectively, reversing the ordering. Equivalent matrix norms have the same asymptotic exponential decay exponent when the leading mode participates, but finite-threshold times can differ. Quantum relative entropy is locally quadratic near the faithful stationary state, so when a participating leading mode sets the asymptotic exponential decay exponent, the relative-entropy exponent is twice that of the state deviation (polynomial factors need not be the same). For example, at an absolute relative-entropy threshold of $10^{-3}$ the coherence preparation reaches the threshold at $122.29$ and $127.19$ for independent and collective dissipation, respectively. Equal numerical thresholds for distinct measures do not represent equal physical proximity. These results distinguish spectral relaxation rates from operational relaxation times. In addition, the Supplemental Material provides physical preparations in each of $\mathcal W_0$ and $\mathcal W_1$ whose trace-distance changes have opposite signs at the same finite time, illustrating the constraint in Sec.~\ref{sec:volume} within a single charge subspace.
	
	\section{Discussion and conclusions}
	We have investigated how correlations between dissipative channels can control relaxation in open quantum spin systems. The central question was whether relaxation rates can be modified while preserving the stationary target and the diagonal dissipative coefficients. We considered networks of spin-$1/2$ sites with pairwise XXZ interactions and correlated excitation-raising and lowering channels. Exploiting the weak $U(1)$ symmetry, we decomposed the Liouvillian into invariant excitation-number-difference sectors. To examine the dynamical consequences of this structure, we studied a three-spin XXZ chain coupled to local boundary reservoirs and a tunably correlated central reservoir. Analytical derivations, full Liouvillian diagonalization, degenerate weak-dissipation theory, and time-domain calculations were used to connect symmetry, the relaxation spectrum, and the actual approach to stationarity.
	
	A central result is the exact charge-resolved spectral sum rule, Eq.~(\ref{eq:networktrace}). In contrast to general inequalities relating individual relaxation rates to their sum \cite{UniversalConjecture,UniversalRates,CovariantRates}, this identity determines the mean decay rate separately in each charge sector, for the specified class of ladder dissipators. Including stationary zeros where present, the mean depends only on the trace of the full raising and lowering Kossakowski matrices. It is independent of the network connectivity, the XXZ interaction strengths, and the off-diagonal dissipative coefficients at fixed matrix trace. Correlations can therefore redistribute rates within each sector while preserving its spectral mean. This exact constraint delineates a freedom for spectral engineering, but does not by itself determine the signs of individual gap responses. Its finite-time counterpart, Eq.~(\ref{eq:vol}), fixes volume contraction separately in each real space of physical charge deviations. At a common faithful target and fixed $G$, strict improvement of trace-distance relaxation for one preparation must be compensated by worsening for another in the same subspace at that time. This extends the use of determinant-based constraints on dissipative evolution \cite{Lorenzo,Dive} to the charge-resolved comparison of correlated ladder generators.
	
	The three-spin model illustrates the physical consequences of this freedom. For equal bare-frequency occupation parameters, we obtained an exact product stationary state and established the necessary and sufficient condition for its uniqueness and global attractiveness under the stated positive-temperature and boundary-rate assumptions. At the isotropic, zero-detuning reference point, changing the central channel from independent to fully collective dissipation reduces the neutral-sector gap by $39.0\%$ and increases the first-coherence gap by $9.7\%$, with the stationary state and diagonal dissipative coefficients held fixed. Varying detuning and correlations can also exchange the sector that sets the global gap, while the gap remains positive and the stationary state remains unique. These results demonstrate selective relaxation control rather than a uniform acceleration of the spectrum.
	
	To elucidate the mechanism, we examined interference between transition amplitudes and the Bohr-frequency structure of the interacting Hamiltonian. Enhancement and suppression of transitions by a common reservoir are familiar from cooperative emission \cite{Dicke,Lehmberg}. The response of a Liouvillian gap, however, cannot in general be inferred from one transition rate or from the existence of bright and dark states. Our degenerate perturbation analysis identifies the role of resonant Bohr-frequency clusters and the mixing of coherences within them. In particular, the first-coherence gap enhancement near the isotropic point is sensitive to anisotropy and detuning. The left--right eigenvector sensitivities quantify how increasing the symmetric contribution and decreasing the antisymmetric contribution compete differently for the two slow modes. Representative temperature and rate-ratio comparisons show that the coherence-gap enhancement can disappear at lower temperature through competition with another Bohr-frequency branch. Thus, in this example, the response to dissipative correlations is governed jointly by the reservoir, its occupation parameters, and the Hamiltonian frequency spectrum.
	
	Time-domain calculations further connect spectral control to relaxation from distinct initial preparations. Whereas state-engineering approaches to accelerated relaxation suppress the participation of slow modes by modifying the initial state \cite{Carollo,Kochsiek,BeatoTeza}, the present approach changes the generator itself while preserving the stationary target. In our sector-selected preparations, the same change in correlations can slow or accelerate the approach to stationarity at a specified trace-distance threshold. As emphasized in studies of the relation between the Liouvillian gap and relaxation time \cite{Mori,Mori2}, an operational relaxation time is not determined by the spectral gap alone. Our results illustrate the additional roles of mode participation, the chosen threshold, and the distance measure; even the ordering of finite-threshold relaxation times need not be preserved when these choices change.
	
	Finally, the generality of the spectral sum rule must be distinguished from the model dependence of individual gap responses. The identity applies to arbitrarily many spins under its stated Hamiltonian and jump-operator assumptions, whereas the opposite gap responses and their transient consequences have been established here for a three-spin chain in specified parameter regimes. The generator is an effective reservoir-engineering model, not in general an equilibrium master equation for the full interacting Hamiltonian. Extensions to larger networks, the influence of network geometry on sector gaps, and microscopic implementations of tunable dissipative correlations remain natural directions for future work. Taken together, the results show how dissipative correlations can provide selective control of quantum relaxation at a common stationary target, subject to exact sector-resolved spectral and finite-time constraints.
	
	\section*{Data availability}
	The numerical data and computational codes supporting the findings of this study are available from the corresponding author upon reasonable request.
	
	\appendix
	\section{Uniqueness and global convergence}\label{app:proof}
	Let $\Lio^\dagger$ denote the Heisenberg generator and suppose $\Lio^\dagger X=i\omega X$ for real $\omega$. The dissipation identity
	\begin{align}
		&\Lio^\dagger(X^\dagger X)-\Lio^\dagger(X^\dagger)X-X^\dagger\Lio^\dagger(X)\nonumber\\
		&=\sum_\mu[L_\mu,X]^\dagger[L_\mu,X]
	\end{align}
	can be averaged in the faithful stationary state~(\ref{eq:steady}). Its left-hand side has vanishing expectation by stationarity and the peripheral eigenoperator condition. Every term on the right is positive semidefinite. Faithfulness implies $[L_\mu,X]=0$ for every nonzero jump. Since $T>0$, both boundary lowering and raising jumps are active. Their sums, differences and products generate the Pauli matrices on sites 1 and 3; commuting with both local matrix algebras implies $X=I_1\otimes X_2\otimes I_3$. The full set of jumps is closed under adjoint up to nonzero scalar factors, so the dissipative contribution to $\Lio^\dagger X$ vanishes and $[H,X]=\omega X$. The coefficients of $\sigma_1^x$ and $\sigma_1^y$ on the left must vanish individually, as the right-hand side acts trivially on site 1. For $J\ne0$ this implies $[\sigma_2^x,X_2]=[\sigma_2^y,X_2]=0$. Alternatively, for $\gamma_C>0$ the active symmetric central jump and its adjoint, together with the site-3 jumps, generate the site-2 raising and lowering operators. Thus the active jumps generate the full matrix algebra even for $J=0$. In either case $X$ is scalar and $\omega=0$ for nonzero $X$. Conversely, if $J=\gamma_C=0$, then $\sigma_2^z$ is conserved and $\tau\otimes\mathrm{diag}(p,1-p)\otimes\tau$ is stationary for every $p\in[0,1]$. Uniqueness fails. The proof uses faithfulness and both raising and lowering jumps; it is not a proof for $T=0$. Thus $\ker\Lio^\dagger=\mathbb C I$, and finite-dimensional rank-nullity gives $\dim\ker\Lio=1$. The CPTP semigroup is bounded, which excludes nontrivial Jordan blocks on the imaginary axis. It also precludes eigenvalues with positive real part. All nonstationary eigenvalues therefore have negative real parts, giving convergence to $\ssrho$ for any initial density matrix. This argument remains valid at $\chi=1$ and $\gamma_C=0$; it does not assume a unique stationary state of the isolated central dissipator.
	
	For fixed $J\ne0$, $\Lio(\gamma_C,\chi)=\Lio_b+\gamma_C(\mathcal M_0+\chi\mathcal M_1)$ converges uniformly in $\chi\in[0,1]$ to the boundary-only generator. Continuity of finite-dimensional spectra and the isolated simple stationary zero imply uniform convergence of the sector and global gaps to their positive boundary-only values. This does not imply differentiability at a branch switch or a uniform bound when $J$ also tends to zero.
	
	\section{Numerical verification and reproducibility}\label{app:num}
	The calculations use Python, NumPy and SciPy. The complex non-Hermitian charge blocks are diagonalized with the dense LAPACK routine \texttt{ZGEEV} through \texttt{scipy.linalg.eig}, as described in Sec.~\ref{sec:results}. The stationary-mode modulus cutoff $10^{-10}$ is an identification threshold, not a convergence tolerance for the eigensolver; the latter has no user-adjustable tolerance. At seven representative points, independent action on all 64 matrix units matches Eq.~(\ref{eq:vec}) to $1.4\times10^{-17}$ (maximum absolute entry). The trace-preservation and Euclidean stationary residuals are below $3.5\times10^{-18}$ and $6.4\times10^{-19}$, respectively. Hermiticity preservation and charge blocking hold exactly; the rank is 63 and precisely one eigenvalue has modulus below $10^{-10}$. The minimum stationary-state eigenvalue is $0.0194523953$. Matching full and block spectra gives a maximum discrepancy of $1.9\times10^{-14}$, and the largest right-eigenvector residual is $1.8\times10^{-14}$. Both leading eigenvalues at the sensitivity point have condition numbers below 1.3. Selected blocks evaluated independently at 50-digit precision agree with double precision to within $7.5\times10^{-16}$.
	
	Separate implementations reproduce 40,804 sector-gap values, 2,408 anisotropy values, 2,004 trace-distance samples, and 1,120 scaled weak-rate gaps, with maximum absolute discrepancies $2.25\times10^{-15}$, $1.32\times10^{-15}$, $1.24\times10^{-14}$, and $5.52\times10^{-11}$, respectively. Direct matrix exponentiation verifies time propagation, and continuous threshold times follow from bracketing and root finding. For Eq.~(\ref{eq:networktrace}), a sparse-matrix construction tests 12 representative networks of two to five spins, including unequal fields, inhomogeneous interactions, and distinct raising and lowering matrices; the maximum normalized trace residual is $8.9\times10^{-16}$.

	\clearpage
	\onecolumngrid
	
	\newcounter{suppsection}
	\renewcommand{\thesuppsection}{S\arabic{suppsection}}
	\newcommand{\suppsection}[1]{%
		\refstepcounter{suppsection}%
		\section*{\thesuppsection.\ #1}%
	}
	\setcounter{equation}{0}
	\setcounter{table}{0}
	\setcounter{figure}{0}
	\renewcommand{\theequation}{S\arabic{equation}}
	\renewcommand{\thetable}{S\arabic{table}}
	\renewcommand{\thefigure}{S\arabic{figure}}
	\def\theHequation{supp.\arabic{equation}}
	\def\theHtable{supp.\arabic{table}}
	\def\theHfigure{supp.\arabic{figure}}
	\def\theHsuppsection{supp.\arabic{suppsection}}
	\begin{center}
		{\Large\bfseries Supplemental Material for ``Charge-resolved spectral sum rule and
			relaxation control in dissipative XXZ spin systems''}\\[1.5ex]
		Alireza Nourmandipour and Roohollah Aliabadi\\[0.5ex]
		{\small Department of Physics, Sirjan University of Technology, Sirjan, Iran}
	\end{center}
	\vspace{1em}
	\twocolumngrid
	
	This supplement gives the explicit resonant projected dissipator, its higher-order corrections, and additional checks of the sector gaps and transient dynamics. The model and conventions are those of the main text: $a_j=\sigma_j^-=|1\rangle_j\langle0|$, $N=\sum_j(I+\sigma_j^z)/2$, $n=(e^{B_0/T}-1)^{-1}$, and $r=e^{-B_0/T}=n/(n+1)$. The state $|0\rangle$ is the bare excited state. Unless otherwise specified, $B_0=T=1$, $J=\Delta=0.5$, and the three rate parameters are $0.01$. All numerical results concern the stipulated finite-dimensional GKLS generator, rather than a microscopic thermal master equation for the interacting Hamiltonian.
	
	\suppsection{Excitation blocks and resonant basis}
	In the computational basis ordered as $000,001,010,011,100,101,110,111$, the diagonal entries of the Hamiltonian are
	\begin{align}
		\big(&3B_0/2+\Delta,\ B_0/2+\delta,\ B_0/2-\Delta-\delta,\ -B_0/2,\nonumber\\
		& B_0/2,\ -B_0/2-\Delta+\delta,\ -B_0/2-\delta,\ -3B_0/2+\Delta\big).
	\end{align}
	The nonzero off-diagonal entries are $J$ on each exchange pair $001\leftrightarrow010$, $010\leftrightarrow100$, $011\leftrightarrow101$, $101\leftrightarrow110$. These expressions follow from the transverse term $J(\sigma_j^+\sigma_{j+1}^-+\sigma_j^-\sigma_{j+1}^+)$. In particular, for $\delta=0$ and $J=\Delta\ne0$, the one-excitation block in the basis $e_1=\ket{011}$, $e_2=\ket{101}$, $e_3=\ket{110}$ is
	\begin{equation}
		H_{N=1}=-\frac{B_0}{2}I_3+J\begin{pmatrix}0&1&0\\1&-1&1\\0&1&0\end{pmatrix}.
	\end{equation}
	The central diagonal element $-J$ in the interaction matrix is the Ising energy of $\ket{101}$, not a transverse exchange contribution. The normalized eigenstates of the interaction block are
	\begin{align}
		\ket{w_1}&=(e_1+e_2+e_3)/\sqrt3, & E_{w,\mathrm{int}}&=J,\\
		\ket{u_1}&=(e_1-2e_2+e_3)/\sqrt6, & E_{u,\mathrm{int}}&=-2J,\\
		\ket{v_1}&=(e_1-e_3)/\sqrt2, & E_{v,\mathrm{int}}&=0.
	\end{align}
	Define $w_2,u_2,v_2$ by complementing every computational bit of $w_1,u_1,v_1$, respectively. This operation is used to construct eigenstates of the interaction Hamiltonian at zero detuning, not asserted to be a symmetry of the dissipative generator. Define $G_0=\ket{111}$ and $F_3=\ket{000}$. In charge $q=1$, frequency $\omega=B_0$ requires equal interaction energies on both sides of the matrix unit. The ordered orthonormal basis of this Bohr eigenspace is
	\begin{equation}
		\mathcal E=(\kb{w_1}{G_0},\ \kb{w_2}{w_1},\ \kb{F_3}{w_2},\ \kb{u_2}{u_1},\ \kb{v_2}{v_1}).\label{eq:clusterbasis}
	\end{equation}
	Here and below the labels $G_0,F_3$ denote vectors, not the mean decay rate $G$ of the main text. Since $J\ne0$, the three interaction energies are distinct, and precisely five pairs satisfy the stated frequency and charge conditions.
	
	\suppsection{Projected dissipator at the isotropic point}
	Set $\gamma_L=\gamma_R=\gamma_C=\epsilon$ and write $\Lio=\Lio_H+\epsilon\mathcal M$. For $E_{ab}=\kb{a}{b}$ in a simultaneous eigenbasis of $H,N$, each matrix element is
	\begin{align}
		\tr(E_{ab}^\dagger\mathcal M E_{cd})
		=\sum_\mu\left[(\ell_\mu)_{ac}(\ell_\mu)^*_{bd}
		-\frac12(\ell_\mu^\dagger\ell_\mu)_{ac}\delta_{bd}
		-\frac12\delta_{ac}(\ell_\mu^\dagger\ell_\mu)_{db}\right],\label{eq:matrixelement}
	\end{align}
	where the physical rate-weighted jumps are $L_\mu=\sqrt\epsilon\,\ell_\mu$. Let $P$ project orthogonally onto Eq.~(\ref{eq:clusterbasis}). Define
	\begin{align}
		f&=2n+1,\qquad b=\frac{4\sqrt3(\chi+2)}9,\qquad c=\frac{\sqrt3(4\chi-7)}{18},\qquad d=-\frac{\sqrt3}{2},\nonumber\\
		\alpha_1&=-\frac{2\chi n+\chi+12n+2}{3},\qquad \alpha_2=-\frac{2(\chi+3)f}{3},\nonumber\\
		\alpha_3&=-\frac{2\chi n+\chi+12n+10}{3},\qquad \alpha_4=\frac{2(\chi-3)f}{3},\qquad \alpha_5=-2f.
	\end{align}
	Direct substitution of the spin matrix elements gives the representation of $P\mathcal MP$ on its range,
	\begin{equation}
		M_{\rm res}=\begin{pmatrix}
			\alpha_1&(n+1)b&0&(n+1)c&(n+1)d\\
			nb&\alpha_2&(n+1)b&0&0\\
			0&nb&\alpha_3&nc&nd\\
			nc&0&(n+1)c&\alpha_4&0\\
			nd&0&(n+1)d&0&\alpha_5
		\end{pmatrix}.\label{eq:matrix}
	\end{equation}
	For example, the $(1,2)$ element originates from the simultaneous lowering amplitudes $\langle w_1|a_j|w_2\rangle=2/3$ and $\langle G_0|a_j|w_1\rangle=1/\sqrt3$, for all three sites. The sum of all entries of the full bare Kossakowski matrix divided by $\epsilon$ is $4+2\chi$; hence this element is $(n+1)(2/3\sqrt3)(4+2\chi)=(n+1)b$. The reverse element is $nb$. The diagonal terms follow from the anticommutators, since the jump terms change both excitation numbers and have no diagonal contribution in this basis. Equation~(\ref{eq:matrixelement}) provides an independent entry-by-entry check.
	
	The diagonal similarity $S=\mathrm{diag}(1,\sqrt r,r,\sqrt r,\sqrt r)$ makes $S^{-1}M_{\rm res}S$ real symmetric. Indeed the off-diagonal pairs related by absorption and emission have equal transformed matrix elements since $(n+1)\sqrt r=n/\sqrt r$. Thus its eigenvalues are real. This does not guarantee that the leading eigenvalue of the full $q=1$ block belongs to this particular frequency cluster; the other clusters must also be compared.
	
	Adding the diagonal entries gives
	\begin{equation}
		\tr M_{\rm res}=-\left(10+\frac{2\chi}{3}\right)(2n+1),\qquad
		\partial_\chi\tr M_{\rm res}=-\frac{2}{3}(2n+1).\label{eq:clustertrace}
	\end{equation}
	By contrast, $\tr_{\mathcal V_1}\mathcal M=-30(2n+1)$ is independent of $\chi$ (the sum of the three bare rates plus the second central self coefficient is $4\epsilon$). The other Bohr projections together compensate the changing trace of this cluster, because the sum of the diagonal-block traces equals the full trace. The full generator mixes distinct frequency clusters at nonzero $\epsilon$, so the cluster is not an exact symmetry sector. Equation~(\ref{eq:clustertrace}) is an additional analytic check, not a new application of the charge-resolved identity to an arbitrary subspace.
	
	\suppsection{Schur complement and cubic correction}
	In a fixed charge block, let $P=P_{q,\omega}$ be the spectral projection of $\Lio_H$ onto $\lambda_0=-i\omega$ and $Q=I-P$ within that block. Write $M_{AB}=A\mathcal M B$ as a map from $\mathrm{ran}\,B$ to $\mathrm{ran}\,A$. Resolving the eigenvector into $p$ and $s$ on $P$ and $Q$ yields
	\begin{align}
		(\lambda_0I_P+\epsilon M_{PP})p+\epsilon M_{PQ}s&=\lambda p,\\
		\epsilon M_{QP}p+(L_{H,QQ}+\epsilon M_{QQ})s&=\lambda s.
	\end{align}
	For fixed nonzero separation from the complementary Bohr frequencies, elimination of $s$ yields
	\begin{equation}
		\left[\lambda_0I_P+\epsilon M_{PP}+\epsilon^2 M_{PQ}
		(\lambda I_Q-L_{H,QQ}-\epsilon M_{QQ})^{-1}M_{QP}\right]p=\lambda p.\label{eq:schur}
	\end{equation}
	This implies $\lambda=\lambda_0+\epsilon\mu+o(\epsilon)$ with $\mu\in\operatorname{spec}M_{PP}$ (including multiplicity). Suppose now that $\mu$ is a simple eigenvalue of $A=M_{PP}$ with $Av=\mu v$, $l^\dagger A=\mu l^\dagger$, $l^\dagger v=1$. Define
	\begin{align}
		R_0&=(\lambda_0I_Q-L_{H,QQ})^{-1},& B&=M_{PQ}R_0M_{QP},\\
		C&=M_{PQ}R_0(M_{QQ}-\mu I_Q)R_0M_{QP}.
	\end{align}
	The analyticity of the reduced problem near a simple $\mu$ permits expansions $\lambda=\lambda_0+\epsilon\mu+\epsilon^2\nu+\epsilon^3\xi+\cdots$ and $p=v+\epsilon v_1+\epsilon^2 v_2+\cdots$, with $l^\dagger p=1$. Inserting into Eq.~(\ref{eq:schur}) and using the first-order inverse expansion gives the reduced matrix $A+\epsilon B+\epsilon^2 C+O(\epsilon^3)$. Matching powers yields
	\begin{align}
		(\mu I_P-A)v_1&=(B-\nu I_P)v,\qquad l^\dagger v_1=0,\\
		(\mu I_P-A)v_2&=(B-\nu I_P)v_1+(C-\xi I_P)v.
	\end{align}
	Left multiplication by $l^\dagger$ gives the coefficients
	\begin{equation}
		\boxed{\nu=l^\dagger Bv,\qquad \xi=l^\dagger(Cv+Bv_1).}\label{eq:cubic}
	\end{equation}
	One can obtain $v_1$ by solving the nonsingular system $(\mu I_P-A+vl^\dagger)v_1=(B-\nu I_P)v$.
	
	In a real operator basis the present generator has matrix $-iW+\epsilon M$ with real $W,M$, and hence $L(-\epsilon)=-L(\epsilon)^*$, where $*$ denotes entrywise conjugation. For a simple \emph{real} $\mu$, both sides select the same local analytic branch, so $\lambda(-\epsilon)=-\lambda(\epsilon)^*$. Writing the series coefficients as $c_k$ implies $(-1)^k c_k=-c_k^*$: even-order terms are purely imaginary and odd-order terms real. The negative-rate continuation is a formal analytic device, not a physical generator. For such a branch, if it determines the sector gap for the rates under consideration,
	\begin{equation}
		g_q=-\epsilon\mu-\epsilon^3\Re\xi+O(\epsilon^5).
	\end{equation}
	The expansion need not be uniform near small Bohr separations, a degeneracy of $\mu$, or a change of the leading branch. A small rate relative to $B_0$ alone is not sufficient for accuracy.
	
	\begin{table*}[t]
		\caption{First- and third-order gap estimates and the full gap, for $\epsilon=0.01$. All values are from a direct matrix-unit implementation independent of the figure-production code.}\label{tab:cubic}
		\begin{ruledtabular}
			\begin{tabular}{ccccc}
				$(\delta,\chi)$ & $q$ & First order & Through cubic order & Full gap\\
				\hline
				$(0,0.5)$ &0&0.02308811518&0.02308702519&0.02308702750\\
				$(0,0.5)$ &1&0.01509477195&0.01509315853&0.01509316090\\
				$(0.25,0)$&1&0.02916889338&0.02536776101&0.02513229871
			\end{tabular}
		\end{ruledtabular}
	\end{table*}
	The cubic coefficient is $\xi\simeq1.0899957182$ and $1.6134233964$ for the first two rows, respectively. The much larger coefficient $\xi\simeq3801.13$ for the third row illustrates the reduced accuracy near close Bohr frequencies. Full diagonalization is used for all finite-rate gaps in the main text.
	
	\suppsection{Additional checks of the gap responses}
	With the parameters in the main text and $\delta=0$, the leading simple eigenvalue in each of the $q=0,1$ blocks was differentiated using left and right eigenvectors. In $q=0$ the single stationary zero was excluded by a modulus threshold $10^{-10}$. The sample spacing was $0.001$ in $\chi$, including both endpoints. At $\chi=0,1$ the formula gives the derivative of the local analytic branch (equivalently the derivative from within the physical interval). Table~\ref{tab:slopes} reports the ranges and the minimum real-part separation of the leading eigenvalue from the next nonstationary eigenvalue in the same sector. They establish sign persistence and branch isolation at the sampled points only, not a proof between samples.
	\begin{table*}[t]
		\caption{Independent 1001-point slope scan. The separation is computed from the two largest eligible real parts at each point.}\label{tab:slopes}
		\begin{ruledtabular}
			\begin{tabular}{cccc}
				$q$&Minimum $\partial_\chi g_q$&Maximum $\partial_\chi g_q$&Minimum real-part separation\\\hline
				0&$-0.0132184842$&$-0.0071119980$&$9.3751\times10^{-4}$\\
				1&$0.0012912538$&$0.0015221445$&$1.5520\times10^{-3}$
			\end{tabular}
		\end{ruledtabular}
	\end{table*}
	The explicit projected matrix was also compared entrywise to Eq.~(\ref{eq:matrixelement}) evaluated by direct action on the 64 matrix units, at all 1001 points. The maximum absolute matrix-element discrepancy was $4.45\times10^{-15}$; the trace check~(\ref{eq:clustertrace}) agreed within $1.07\times10^{-14}$. The largest discrepancy from exact symmetry after applying $S$ was $8.89\times10^{-16}$. These checks used NumPy 2.3.5, SciPy 1.17.0, and the complex LAPACK \texttt{ZGEEV} routine via \texttt{scipy.linalg.eig}. The latter has no user-specified convergence tolerance. The above zero-mode threshold is an identification criterion, not an eigensolver tolerance. The scripts, CSV of slopes and JSON summary accompany this supplement.
	
	\suppsection{Trace-distance and relative-entropy scales}
	For the two initial states of the main text, write $\rho_D=\tau\otimes\kb{D}{D}$, $\rho_X=\tau\otimes(\tau+c\sigma^x)\otimes\tau$, where $\tau=\mathrm{diag}(r,1)/(1+r)$ and $c$ is real. The positivity condition on the middle factor is $|c|\le\sqrt r/(1+r)$. The singlet lies in a two-spin single-excitation sector on which $\tau\otimes\tau$ is scalar with eigenvalue $r/(1+r)^2$. The unique positive eigenvalue of $\kb{D}{D}-\tau\otimes\tau$ is therefore $1-r/(1+r)^2$. Tensoring with the normalized positive matrix $\tau$ leaves the trace norm unchanged. The coherence deviation has trace norm $2|c|$. Hence
	\begin{equation}
		D_D(0)=1-\frac{r}{(1+r)^2},\qquad D_X(0)=|c|.
	\end{equation}
	For $c=0.2$ the independent computation using direct exponentiation and continuous root finding at the threshold $10^{-3}$ gives $227.27730,376.58313$ for $\rho_D$ and $323.42983,304.99967$ for $\rho_X$, in the independent and collective cases, respectively. These values do not imply a threshold-independent time ordering.
	
	When a leading conjugate pair in $q=\pm1$ with eigenvalues $-g\mp i\omega$ participates, its Hermitian deviation can be written as $e^{-gt}(z e^{-i\omega t}R+z^*e^{i\omega t}R^\dagger)$ with $[N,R]=R$. The phase rotation is a unitary conjugation by $e^{-i\omega tN}$, and thus does not affect its trace norm. Provided the pair is isolated in real part and its projection is nonzero, it gives a true asymptotic trace-norm prefactor; subleading modes can still be important for finite thresholds. More generally polynomial factors from decaying Jordan blocks do not change the exponential decay exponent.
	
	For a positive definite $A$, the logarithm has the integral representation
	\begin{equation}
		\log A=\int_0^\infty\left[\frac{I}{1+s}-(A+sI)^{-1}\right]ds,
	\end{equation}
	and its Fr\'echet derivative is
	\begin{equation}
		\mathcal T_A[Y]=\int_0^\infty(A+sI)^{-1}Y(A+sI)^{-1}\,ds.
	\end{equation}
	For a Hermitian trace-zero perturbation $Y$ of the faithful stationary state, expansion of $D_{\rm rel}(\rho_*+Y\|\rho_*)=\tr[(\rho_*+Y)(\log(\rho_*+Y)-\log\rho_*)]$ gives
	\begin{equation}
		D_{\rm rel}(\rho_*+Y\|\rho_*)=\frac12\tr[Y\mathcal T_{\rho_*}[Y]]+O(\|Y\|^3).
	\end{equation}
	The linear term vanishes by trace normalization, and the quadratic form is strictly positive for nonzero Hermitian $Y$. Hence when the state deviation has exponential decay exponent $g$, the relative entropy has exponent $2g$ in the asymptotic regime. Equal numerical thresholds on the trace distance and relative entropy should not be equated to equal physical proximity.

	\suppsection{Finite-time physical examples}
	To illustrate the finite-time constraint in the main text, take $\delta=0$, the reference parameters, and initial states $\rho_X=\rho_*+0.01X$ with the four Hermitian traceless directions
	\begin{align}
		X_a&=\kb{011}{011}-\kb{111}{111},\\
		X_b&=\kb{101}{110}+\mathrm{H.c.},\\
		X_c&=\kb{001}{011}+\mathrm{H.c.},\\
		X_d&=\kb{010}{101}+\mathrm{H.c.}.
	\end{align}
	The first two belong to $\mathcal W_0$, the others to $\mathcal W_1$. Each has operator norm one; the minimum eigenvalue of $\rho_*$ is about $0.0194524$, hence all four preparations are positive definite by the operator-norm bound. The trace distances are evaluated by direct matrix exponentiation of the independently constructed Liouvillian. Table~\ref{tab:witness} illustrates opposite changes within each individual physical sector; these directions are examples, not global optimizers. The comparison is at the same time and for the same initial state under both generators. In the neutral sector the real physical deviation dimension is 19, with determinant $e^{-20Gt}$; the dimensions in the positive absolute-charge sectors are 30, 12, and 2, with determinants $e^{-30Gt}$, $e^{-12Gt}$, and $e^{-2Gt}$, respectively. Numerically the log determinants computed in orthonormal real Hermitian bases at $t=1,20,50$ for $\chi=0,1$ agree with these expressions to within $4.5\times10^{-12}$ in absolute value.
	\begin{table}[ht]
		\caption{Finite-time witnesses at the reference parameters. $D$ is the trace distance to the common stationary state.}\label{tab:witness}
		\begin{ruledtabular}
			\begin{tabular}{ccccc}
				Direction & $|q|$ & $B_0t$ & $D_{\chi=0}$ & $D_{\chi=1}$\\\hline
				$X_a$ &0&20&0.00534252&0.00524496\\
				$X_b$ &0&20&0.00552979&0.00687254\\
				$X_c$ &1&200&0.000308522&0.000247369\\
				$X_d$ &1&200&0.0000395059&0.000126988
			\end{tabular}
		\end{ruledtabular}
	\end{table}
	
	\suppsection{Channel sensitivities and slow eigenoperators}
	For simple leading branches, differentiation of the eigenvalue equation gives
	\begin{equation}
		\partial_\chi g_q=-\gamma_C\Re\frac{u_q^\dagger(\mathcal M_{+,q}-\mathcal M_{-,q})v_q}{u_q^\dagger v_q},
	\end{equation}
	with $\mathcal M_\pm=(n+1)\D[A_\pm]+n\D[A_\pm^\dagger]$. The separate contributions at $\chi=0.5,\delta=0$ are listed in Table~\ref{tab:channel}. Central finite differences with step $10^{-5}$ agree with the reported derivatives within $1.2\times10^{-11}$. The eigenvectors were computed by complex non-Hermitian diagonalization of the directly constructed blocks. The right eigenoperators were normalized in Hilbert--Schmidt norm and transformed to the simultaneous energy and excitation-number basis defined above. For $q=0$, the squared norm in the diagonal population subspace is $0.9999836404$, with the largest squared coefficients on $\kb{G_0}{G_0}$ (44.0984\%), $\kb{u_1}{u_1}$ (40.3176\%), and $\kb{w_1}{w_1}$ (8.4689\%). For $q=1$, the squared norm in Eq.~(\ref{eq:clusterbasis}) is $0.9998993794$, with the largest coefficients on $\kb{w_1}{G_0}$ (75.7388\%), $\kb{w_2}{w_1}$ (15.0508\%), and $\kb{v_2}{v_1}$ (4.8065\%). These are weights in the right eigenoperator, not density-matrix probabilities; the channel sensitivities also require the left eigenvector.
	\begin{table*}[t]
		\caption{Channel-resolved sensitivities. The last two columns give contributions to $\partial_\chi g_q$.}\label{tab:channel}
		\begin{ruledtabular}
			\begin{tabular}{ccccc}
				$q$&$S_q^+$&$S_q^-$&$-\gamma_C S_q^+$&$\gamma_C S_q^-$\\\hline
				0&$-0.362803$&$-1.476704$&$0.00362803$&$-0.01476704$\\
				1&$-0.439834$&$-0.300512$&$0.00439834$&$-0.00300512$
			\end{tabular}
		\end{ruledtabular}
	\end{table*}
	
	\suppsection{Representative temperature and rate-ratio checks}
	Fix $B_0=1$, $J=\Delta=0.5$, $\delta=0$, $\gamma_L=\gamma_R=\gamma_b=0.01$, with $\gamma_C=k\gamma_b$. Define $R_q=100[g_q(1)-g_q(0)]/g_q(0)$, where only the correlation parameter differs between the two gaps. The nine sampled $(T,k)$ combinations in Table~\ref{tab:robust} demonstrate that the endpoint enhancement of $g_1$ is not universal, even at isotropy. At $T=0.5,k=1$, numerical root finding of the difference of the real parts of competing leading branches yields $\chi\simeq0.33094825$. The eigenvalues there are approximately $-0.0095586251-0.999982875i$ and $-0.0095586251+0.499969244i$. Their imaginary parts remain distinct, so the switch is not an eigenvalue coalescence. The root was computed using Brent's method with absolute parameter tolerance $10^{-13}$; the quoted digits describe the numerical result, not a certified interval. All gap values use the full generator. The table compares endpoints only and does not establish monotonicity in $\chi$ or a continuous domain of robustness. The independent scripts and numerical records are supplied with the data and code archive.
	\begin{table*}[t]
		\caption{Percentage endpoint changes $(R_0,R_1)$ for selected temperatures $T$ and central-to-boundary rate ratios $k$. Each entry gives the neutral and first-coherence responses, respectively.}\label{tab:robust}
		\begin{ruledtabular}
			\begin{tabular}{cccc}
				$T$ & $k=0.5$ & $k=1$ & $k=2$\\\hline
				0.5&$(-37.26,-20.20)$&$(-49.34,-25.09)$&$(-57.67,-29.83)$\\
				1&$(-28.17,+6.40)$&$(-38.98,+9.73)$&$(-46.66,+12.64)$\\
				2&$(-21.49,+1.38)$&$(-31.93,+2.51)$&$(-39.96,+3.55)$
			\end{tabular}
		\end{ruledtabular}
	\end{table*}
	
\end{document}